\documentclass{l4dc2027}

\title[DPC for Greenhouse Climate Control]{Differentiable Predictive Control for Greenhouse Climate: A Comparison with Nonlinear MPC }
\usepackage{times}
\usepackage{xcolor}
\author{%
 \Name{SOUMO Emmanuel Arnaud} \Email{esoumo@lincoln.ac.uk}\\
 \addr School of Engineering and Physical Sciences, University of Lincoln, Lincoln
 \AND
 \Name{Athanasios Polydoros} \Email{APolydoros@lincoln.ac.uk}\\
 \addr School of Engineering and Physical Sciences, University of Lincoln, Lincoln
}

\begin{document}

\maketitle

\begin{abstract}
Greenhouse cultivation supports year-round food production but requires substantial energy
and CO$_2$ to regulate indoor climate. Nonlinear model predictive control (MPC) trades crop
growth against these resources, but solves a nonlinear program online at every step.
Differentiable predictive control (DPC) instead trains an explicit neural policy offline by
backpropagating the economic closed-loop cost through a differentiable model, here a neural
ordinary differential equation identified from plant data, so that online control reduces to
one evaluation of the policy ($0.35\,\mathrm{ms}$ against $0.4\,\mathrm{s}$). How much
performance is lost on the true plant when this model is learned, and how it can be recovered,
remain largely unexplored. We study these questions in what is, to our knowledge, the first
application of DPC to greenhouse climate control. In closed-loop simulations of lettuce
cultivation, evaluating each policy both on its learned model and on the plant, the policy came, on its learned model, within 13--18\,\% of the cost of an exact-model MPC on the
plant, but cost two to three times as much on the plant: optimising against the learned model drives the policy onto the
active humidity constraint as the model sees it, where identification error becomes violation.
Tightening the humidity limit in training by twice the one-step model error and training on
episodes no longer than the MPC horizon lowered the cost by $42$--$59\,\%$ and the gap between
model and plant to $1$--$5\,\%$, whereas either alone left a gap of $15$--$104\,\%$. The policy
then cost $17$--$19\,\%$ more than the exact-model MPC with the same tightening, but
$22$--$26\,\%$ less than the same MPC predicting with the learned model, which re-optimizes
onto the model's constraint at almost every step. With equal tightening, the MPC remained
cheaper up to four times the nominal sensor noise. On seven unseen weather years, the policy
kept the crop yield within $1\,\%$ of that of the MPC, but its humidity violations increased.
These results suggest that an explicit policy can exploit a learned model more robustly than an
MPC that re-optimizes against it.
\end{abstract}

\section{Introduction}

Differentiable predictive control (DPC) \citep{drgovna2022differentiable} occupies an
intermediate position between implicit model predictive control (MPC), which solves an optimal
control problem online at every sampling instant, and explicit or approximate MPC, which computes
or learns a control law offline \citep{bemporad2002explicit,hertneck2018learning}. In
DPC, a neural policy is trained offline by backpropagating the closed-loop cost of a predictive
control problem through a differentiable model of the plant. Input constraints are enforced
by the structure of the policy, and state constraints are typically handled through penalties.
At run time, the control action is obtained by a single evaluation of the policy. Unlike
approximate MPC, DPC does not require solutions of an optimal control problem for
supervision; unlike model-free reinforcement learning (RL), it exploits the exact gradient
of the cost through the model. A natural modelling choice is therefore a differentiable
state-space model learned from data, such as a neural ordinary differential equation (neural
ODE) \citep{chen2018neural}.

This combination raises questions that are central to learning-based control
\citep{hewing2020learning}, yet remain largely unexplored for DPC. First, a policy
 optimised by gradient descent through a learned model is optimal for that model, not
necessarily for the plant. When a state constraint is active at the economic optimum,
the policy may exploit the identification error and violate the constraint on the true
system, a failure mode known from model-based RL \citep{janner2019trust}. How much
closed-loop performance is lost this way, and can it be recovered without changing the
learning method? Second, robust MPC handles model error by tightening the constraints
\citep{mayne2005robust}; whether a tightening derived from the identification error does the
same for DPC is open. Third, an implicit MPC that operates on a constraint may be sensitive
to measurement noise, whereas a learned policy that keeps its distance from it may not be, if
both are given the same tightening. Fourth, if the policy remains more costly than an MPC with
the exact model, is this the price of the explicit policy or of the learned model?

Greenhouse climate control provides a demanding testbed for these questions. Its
dynamics are nonlinear and strongly coupled: heating raises the air temperature and lowers
the relative humidity, and ventilation changes temperature, humidity and CO$_2$
concentration at once \citep{jung2020model,xu2020performance,yu2025prediction}. The
control objective is economic, trading crop growth against energy and CO$_2$
supply \citep{van2010optimal}. Moreover, \citet{van2003sensitivity} found that the humidity constraint dominates economically optimal greenhouse climate control, and the main disturbances, the weather, are known only through forecasts. Greenhouses are also increasingly used to secure food production with fewer resources
\citep{food2017future,mba2025enhancing}.

MPC is the established approach to greenhouse climate control
\citep{blasco2007model,svensen2024chance,panagopoulos2025cascaded}, but it
typically requires a first-principles model \citep{bersani2020model} and the repeated
online solution of a nonlinear optimization problem. Learned prediction models
\citep{arnaud2026data,boersma2024bayesian} remove the first requirement but not the second; RL
learns a policy offline but satisfies the constraints less reliably than MPC
\citep{morcego2023reinforcement}, which has motivated hybrid approaches
\citep{mallick2025reinforcement,msaad2025rl}. DPC has been applied to building climate control \citep{salter2026differential}, for example to coordinate residential HVAC operation with local renewable-energy generation while maintaining occupant thermal-comfort constraints. To the best of our knowledge, however, it has not previously been applied to greenhouse climate control. The contributions of this paper are as follows.
\begin{itemize}
  \item \textbf{DPC for greenhouse climate control} from a learned neural ODE, with forecast
  inputs and an output layer that enforces the input magnitude, rate and switching rules.
  \item \textbf{Model--plant decomposition.} Evaluating every policy on its learned model and on
  the plant shows that the model gradient drives the policy onto the constraint of the model, so
  that identification error appears directly as constraint violation.
  \item \textbf{Constraint tightening and episode length.} A tightening set from the identification error and training episodes as long as the MPC horizon, rather than twice as long, are complementary: each alone leaves a model--plant gap of 15--104\,\%, together 1--5\,\%.
  \item \textbf{Comparison with nonlinear MPC} under forecast error, measurement noise and unseen
  weather years, with the same tightening in both controllers and with the MPC predicting with
  the learned model: the exact-model MPC was cheaper up to four times the nominal noise, but
  given the same learned model the policy was 22--26\,\% cheaper.
\end{itemize}

\section{Optimization Problem}
\label{sec:ocp}
The plant is the lettuce greenhouse model of \citet{van1994greenhouse}.
Its state $x \in \mathbb{R}^4$ comprises the crop dry weight, the
indoor CO$_2$ concentration, air temperature and humidity; the inputs $u \in \mathbb{R}^3$ are the
CO$_2$ supply, the ventilation and the heating; the disturbances $d \in \mathbb{R}^4$ are the solar
radiation, the outdoor CO$_2$ concentration, temperature and humidity. The output $y = h(x)$
expresses the state in the quantities of the climate limits, among them the relative humidity.
Sampled with a period of $T_s = 900$\,s, the plant is
\begin{equation}
  x_{k+1} = F(x_k, u_k, d_k), \qquad y_k = h(x_k).
  \label{eq:plant_discrete}
\end{equation}
The MPC uses $F$ directly, whereas the DPC never sees its equations and is trained on a model
learned from data generated with it.

\subsection{Objective and constraints}
The economic performance over one sampling period is measured by the stage cost $\ell_k$, with
the normalized violation $v_{j,k}$ of the limits on output $j$,
\begin{equation}
  \ell_k = -c_y\,(y_{1,k+1} - y_{1,k}) + c_u^\top u_k + \sum_{j=2}^{4} w_j\, v_{j,k+1}, \qquad
  v_{j,k} = \frac{[\,y_{j,k}^{\min} - y_{j,k}\,]_+ + [\,y_{j,k} - y_{j,k}^{\max}\,]_+}{y_{j,k}^{\max} - y_{j,k}^{\min}},
  \label{eq:stage_cost}
\end{equation}
where $[\cdot]_+ = \max(0,\cdot)$. The first term rewards the increase in crop dry weight, the second charges the use of CO$_2$, ventilation and heating, and the third penalizes violations of the climate limits. The weights are $c_y = 100$, $c_u = [10,\ 1,\ 1]^\top$ and $w = [w_2,\ w_3,\ w_4] = [10^2,\ 10^2,\ 10^4]$ for CO$_2$, temperature, and relative humidity, so that keeping the humidity within its limits takes priority over the other climate limits and over the economic terms. The climate limits depend on whether period $k$ falls in the day ($d_{1,k} \ge 10$\,W\,m$^{-2}$) or the night: by day, CO$_2$ 800--1600\,ppm and temperature 15--20\,$^\circ$C; by night, CO$_2$ at most 1600\,ppm and temperature 10--15\,$^\circ$C; relative humidity 50--75\,\% at all times. Because the weather may make them impossible to satisfy at all times, they are soft constraints through \eqref{eq:stage_cost}. The inputs are subject to the hard constraints
\begin{equation}
  \underline{u}_k \le u_k \le \overline{u}_k, \qquad
  -\Delta u_{\max} \le u_k - u_{k-1} \le \Delta u_{\max},
  \label{eq:input_constraints}
\end{equation}
with $\Delta u_{\max} = 0.1\,u_{\max}$. The bounds $\underline{u}_k$ and $\overline{u}_k$ are $0$ and $u_{\max}$, except for the CO$_2$ supply $u_1$: at night it must be zero, and the valve may then close within one period irrespective of the rate limit; by day it must be at least $0.1$\,mg\,m$^{-2}$\,s$^{-1}$, unless the measured CO$_2$ concentration exceeds $1500$\,ppm.

\subsection{Finite-Horizon Problem}
At time $k$, given the measured state $x_k$, the previous input $u_{k-1}$ and the weather forecast $d_{k|k}$, \dots, $d_{k+N-1|k}$ over a horizon of $N = 24$ periods (six hours), the optimal control problem reads
\begin{equation}
  \min_{u_0, \dots, u_{N-1}} \sum_{i=0}^{N-1} \ell_i
  \quad \text{s.t.} \quad
  \begin{aligned}[t]
  &x_{i+1} = \mathcal{F}(x_i, u_i, d_i),\;\; y_i = h(x_i),\;\; u_i \text{ satisfies } \eqref{eq:input_constraints},\;\; x_0 = x_k,
  \end{aligned}
  \label{eq:ocp}
\end{equation}
where the index $i$ denotes the prediction for time $k+i$ made at time $k$ (so that $d_i = d_{k+i|k}$) and $\mathcal{F}$ is the prediction model. The forecast is the true future weather (oracle), the current weather held over
the horizon (persistence), or the prediction of the learned weather model of
Section~\ref{subsec:weather}; in all cases $d_{k|k}$ is the measured current weather, and
the plant always evolves with the true weather. The nonlinear MPC baseline uses the plant model \eqref{eq:plant_discrete}, $\mathcal{F} = F$, and solves \eqref{eq:ocp} online at every sampling instant by multiple shooting with CasADi and IPOPT, using the measured state without a state estimator; for comparison, it is also run with
the upper humidity limit lowered by the margin of Section~\ref{subsec:margin}, and with the
learned model of Section~\ref{subsec:node}, $\mathcal{F} = F_\theta$, with and without that
margin. All variants are scored against the true limits. The DPC policy (Section~\ref{sec:methods}) uses the learned model, $\mathcal{F} = F_\theta$, and is trained offline by differentiating the same stage cost through closed-loop trajectories; online, it evaluates a network without solving \eqref{eq:ocp}.

\section{Differentiable Predictive Control with a Neural ODE Model}
\label{sec:methods}
\subsection{Neural ODE Model}
\label{subsec:node}
The plant dynamics are assumed unknown and are replaced by a neural network $f_\theta$ that approximates the time derivative of the state,
\begin{equation}
  \dot{x}(t) \approx \sigma_{\dot{x}} \odot f_\theta\bigl(\bar{x}(t), \bar{u}(t), \bar{d}(t)\bigr) + \mu_{\dot{x}},
  \label{eq:node}
\end{equation}
where $\bar{z} = (z - \mu_z)/\sigma_z$ denotes a normalized variable and $\odot$ the element-wise product; $f_\theta$ has one hidden layer of $32$ units. It is trained to minimise the one-step prediction error of \eqref{eq:node} integrated with a
fourth-order Runge--Kutta step, on $192\,000$ transitions of the plant ($2000$ one-day trajectories under random inputs within the actuator limits, with weather from the training part of the record), with AdamW for $500$ epochs (learning rate $3\times10^{-4}$, cosine decay). Integrated over one period with $u_k$ and $d_k$ held constant and restricted to the admissible state range, \eqref{eq:node} defines the prediction model $\hat{x}_{k+1} = F_\theta(x_k, u_k, d_k)$, which is differentiable with respect to $x_k$ and $u_k$; the outputs follow from the known map, $\hat{y}_k = h(\hat{x}_k)$.

\subsection{Weather forecast}
\label{subsec:weather}
Both controllers receive the same forecast of the four disturbances over the horizon, of three
possible kinds. The \emph{oracle} forecast is the recorded future weather, an upper bound on
forecast quality. The \emph{persistence} forecast holds the current measurement,
\(d_{k+i\mid k}=d_k\), and so carries no information about the coming day--night transitions.
The \emph{learned} forecast is a latent neural ODE \citep{rubanova2019latent}: a GRU encoder
($64$ units) maps the last six hours of weather and the time of day to a $32$-dimensional latent
state. A $\tanh$ network ($2\times64$ units) propagates this state with one Runge--Kutta step per
period, and a linear decoder turns it into a correction to persistence. It is trained with AdamW
to minimise the six-hour mean squared error on the training part of the record, keeping the last
$15\,\%$ for validation. Six hours ahead, it reduced the RMSE of persistence from 142 to
101\,W\,m$^{-2}$ for radiation and from 2.02 to 1.56\,$^\circ$C for outdoor temperature, but not
for humidity, so its accuracy lies between that of persistence and the oracle.

\subsection{DPC Policy and Training}
\label{subsec:dpc}
\subsubsection{Policy.}
The control law is a feedforward neural network with parameters $\phi$ and two hidden layers of $128$ units. At time $k$ it receives the normalized state, the outputs $h(x_k)$, the previous input, the weather forecast over the next $N = 24$ periods and, for each of these periods, a binary day--night flag $\delta$, which marks the switch of the climate limits more clearly than the normalized radiation:
\begin{equation}
  z_k = \mathrm{NN}_\phi\bigl(\bar{x}_k,\, h(x_k),\, u_{k-1},\, \bar{d}_{k:k+N-1},\, \delta_{k:k+N-1}\bigr) \in \mathbb{R}^3 .
  \label{eq:policy_net}
\end{equation}
The output is mapped to an admissible input in two steps: a target is placed inside the input box by a sigmoid, and the input moves towards it by at most the rate limit,
\begin{equation}
  u_k^{\mathrm{t}} = \underline{u}_k + (\overline{u}_k - \underline{u}_k) \odot \operatorname{sig}(z_k), \qquad
  u_k = u_{k-1} + \operatorname{clip}\bigl(u_k^{\mathrm{t}} - u_{k-1},\, -\Delta u_{\max},\, \Delta u_{\max}\bigr),
  \label{eq:policy_out}
\end{equation}
with the bounds of \eqref{eq:input_constraints}, including the CO$_2$ rules. The actuator and rate limits are thus satisfied by construction for every network output, whereas the climate limits are enforced only through the penalty in \eqref{eq:stage_cost}. Equations \eqref{eq:policy_net}--\eqref{eq:policy_out} define the policy $u_k = \pi_\phi(x_k, u_{k-1}, d_{k:k+N-1})$; online, the controller evaluates it once per sampling instant, without solving an optimization problem or using $F_\theta$.

\subsubsection{Training.}
The policy parameters are obtained by minimizing the expected closed-loop cost over episodes of $T_e$ periods simulated on the neural ODE,
\begin{equation}
  \min_{\phi}\; \mathbb{E}\left[ \frac{1}{T_e} \sum_{k=0}^{T_e-1} \ell_k \right]
  \quad \text{s.t.}\quad u_k = \pi_\phi(x_k, u_{k-1}, d_{k:k+N-1}), \quad
  x_{k+1} = F_\theta(x_k, u_k, d_k),
  \label{eq:dpc_problem}
\end{equation}
where the expectation is taken over initial conditions drawn from the training trajectories and weather sequences from the training part of the record, $30\,\%$ of them made colder because the held-out period is colder than most of the training record. One policy is trained for each forecast, with the forecast it receives in operation. Because $F_\theta$, $h$, $\ell$ and $\pi_\phi$ are differentiable almost everywhere, the gradient with respect to $\phi$ is computed by backpropagation through the entire closed-loop rollout, and the parameters with the lowest cost on a fixed validation set are retained. Every policy is trained with five random seeds.

\emph{Relation to the MPC problem.} The policy is not trained to reproduce the solution of
\eqref{eq:ocp}: both controllers use the same information and stage cost, but the MPC optimizes
an open-loop sequence over $N$ steps and re-solves at every step, whereas the DPC optimizes one
feedback law over closed-loop rollouts of $T_e$ steps. Two lengths are compared:
$T_e = 2N = 48$, which scores every action of the first half of an episode over at least $N$
further steps, and $T_e = N = 24$, the MPC horizon, which rolls the learned model less far from
the measured state, so that its errors compound less. Policies without and with the margin are trained with both lengths.

\subsubsection{Humidity margin.}
\label{subsec:margin}
A policy that holds the humidity exactly on its limit in the learned model exceeds it on the
plant by the error of the model. A second set of policies is therefore trained against the
humidity limit lowered by a margin of 2.7\,\%RH; all evaluations use the true 75\,\% limit.
The margin was set to twice the one-step RMSE of the neural ODE in relative humidity,
1.34\,\%, measured under random inputs on five independent 40-day validation trajectories from
the training weather (Section~\ref{subsec:node_accuracy}), so that no held-out data enter its
choice. A single margin was set in this way, before any closed-loop test, and was not adjusted
afterwards. The MPC is also run with the same 2.7\,\%RH margin in \eqref{eq:ocp}, so that both
controllers plan against the same tightened limit.

\subsection{Evaluation protocol}
\label{subsec:protocol}
All controllers are run in closed loop on the plant \eqref{eq:plant_discrete} for four 40-day
growing periods on held-out weather, with each of the three forecasts, and scored with the true
state and weather; DPC results are averaged over the five training seeds. Every DPC policy is
also run on the neural ODE, so that the difference between its cost on the model and on the
plant is the loss due to model error. For robustness, the controllers receive the state with
Gaussian noise, clipped to the admissible range, of standard deviation $\lambda\sigma_{\mathrm{s}}$,
$\lambda \in \{0.5, 1, 2, 4, 8\}$, with five noise sequences per period shared by all
controllers. The nominal $\sigma_{\mathrm{s}}$ is $0.1\,^\circ$C in temperature and
0.3--0.4\,\%RH in humidity, the resolution of greenhouse climate sensors
\citep{albuja2025microclimate}, $0.5$\,g\,m$^{-2}$ in dry weight, below the error of a tray-level
lettuce biomass sensor \citep{munser2025precise}, and ${\approx}5.5$\,ppm in CO$_2$; larger
$\lambda$ stands in for the larger errors of real greenhouses. Controllers are also compared
with the economic performance indicator (EPI) of \citet{morcego2023reinforcement}, the crop
revenue minus the heating and CO$_2$ costs, and run on further years of weather
(Section~\ref{subsec:years}).

\emph{Accuracy of the learned model.}\label{subsec:node_accuracy} Under random inputs, relative
humidity was the least accurate output of the neural ODE. Its one-step RMSE was 1.34\,\% on five
40-day validation trajectories from the training weather, the value from which the margin is
set. On held-out weather, it was 1.24\,\% one step ahead and 2.76\,\% six hours ahead in open
loop.

\section{Results and Discussion}
\label{sec:results}
\subsection{Closed-loop performance without measurement noise}
\label{subsec:noisefree}
\begin{table}[t]
\caption{Closed-loop results on the plant without measurement noise, mean over the four 40-day
growing periods, for the oracle (O), persistence (P) and learned (L) forecasts. DPC: mean over
five training seeds ($\pm1$ standard deviation of the total cost); each was trained with the
forecast it is evaluated with. Total and violation cost (the last term of
\eqref{eq:stage_cost}, summed over the period) in $10^{3}$ units of the stage cost, excesses in
\%RH\,h and $^\circ$C\,h, dry weight in g\,m$^{-2}$, EPI in Hfl\,m$^{-2}$. Exact model / neural
ODE: the prediction model of the MPC. RH margin: the controller plans against the humidity limit
lowered by 2.7\,\%RH. $T_e$: episode length of DPC training.}
\label{tab:main}
\centering
\footnotesize
\setlength{\tabcolsep}{3pt}
\begin{tabular}{llrrrrrrrr}
\hline
 & & \multicolumn{2}{c}{MPC, exact model} & \multicolumn{2}{c}{MPC, neural ODE}
   & \multicolumn{2}{c}{DPC, $T_e{=}48$} & \multicolumn{2}{c}{DPC, $T_e{=}24$} \\
\cline{3-4}\cline{5-6}\cline{7-8}\cline{9-10}
 & & no margin & RH margin & no margin & RH margin & no margin & RH margin & no margin & RH margin \\
\hline
Total cost & O & 170.0 & 201.4 & 1341.8 & 317.5 & $406{\pm}21$ & $282{\pm}12$ & $283{\pm}38$ & $237{\pm}3$ \\
 & P & 175.2 & 206.7 & 1353.9 & 331.0 & $608{\pm}64$ & $283{\pm}5$ & $417{\pm}50$ & $246{\pm}4$ \\
 & L & 181.2 & 211.2 & 1256.9 & 316.0 & $483{\pm}53$ & $273{\pm}4$ & $320{\pm}41$ & $246{\pm}3$ \\
\hline
Violation cost & O & 13.9 & 18.8 & 1191.9 & 144.2 & 232.5 & 81.8 & 109.0 & 34.6 \\
 & P & 20.2 & 25.2 & 1204.7 & 158.1 & 437.4 & 83.3 & 246.2 & 47.5 \\
 & L & 13.5 & 18.3 & 1094.0 & 130.2 & 305.1 & 68.3 & 143.7 & 39.6 \\
\hline
RH excess & O & 0 & 0 & 735 & 78 & 133 & 35 & 54 & 5 \\
 & P & 0 & 0 & 739 & 82 & 258 & 34 & 137 & 12 \\
 & L & 0 & 0 & 675 & 70 & 179 & 27 & 75 & 8 \\
\hline
T excess & O & 19 & 16 & 54 & 44 & 63 & 80 & 90 & 71 \\
 & P & 100 & 97 & 136 & 134 & 137 & 119 & 161 & 118 \\
 & L & 7 & 10 & 29 & 25 & 66 & 74 & 109 & 68 \\
\hline
Dry weight & O & 171.5 & 167.5 & 173.5 & 169.8 & 170.3 & 167.1 & 169.3 & 166.3 \\
 & P & 171.6 & 167.6 & 173.5 & 169.9 & 171.7 & 167.6 & 170.6 & 167.1 \\
 & L & 170.7 & 166.8 & 173.0 & 169.2 & 170.6 & 166.6 & 169.6 & 165.7 \\
\hline
EPI & O & 3.24 & 3.01 & 3.31 & 3.10 & 3.08 & 2.86 & 3.04 & 2.84 \\
 & P & 3.25 & 3.03 & 3.32 & 3.10 & 3.10 & 2.87 & 3.06 & 2.87 \\
 & L & 3.16 & 2.94 & 3.22 & 3.00 & 3.05 & 2.82 & 3.01 & 2.80 \\
\hline
\end{tabular}
\end{table}
Table~\ref{tab:main} summarises the noise-free runs. The MPC and the DPC without margin produced
nearly identical crops (170.3--171.7\,g\,m$^{-2}$). With the oracle forecast, the DPC cost more
than twice as much as the MPC ($(406\pm21)\times10^{3}$ against $170.0\times10^{3}$), almost entirely through humidity: 133\,\%RH\,h of excess against none. Trained with the margin and
$T_e = 48$, the DPC cost 31--53\,\% less (273--283$\times10^{3}$), with a quarter or less of the
humidity excess, at the price of 2\,\% less crop and a 7--8\,\% lower EPI. The same margin raised
the cost of the MPC by 17--18\,\% (201.4--211.2$\times10^{3}$): it had no humidity violations to
remove, and the additional ventilation pushed the daytime CO$_2$ below its lower limit more
often (CO$_2$ violation cost 12.4 to 17.6$\times10^{3}$, oracle). Without margin, training with $T_e = 24$ instead of 48 lowered the cost by 30--34\,\% (283--417$\times10^{3}$), but the humidity excess remained high (54--137\,\%RH\,h). Adding the margin at $T_e = 24$ lowered it by a further 16--41\,\% (237--246$\times10^{3}$; 42--59\,\% less than without margin and $T_e = 48$, 10--16\,\% less than with the margin and $T_e = 48$), with 5--12\,\%RH\,h of humidity excess at a similar crop and EPI. These policies cost 17--19\,\% more than the MPC with the same margin, but 22--26\,\% less than the MPC predicting with the neural
ODE. The forecast mattered little: persistence and the learned forecast raised the cost of the
MPC by 3 and 7\,\%, and that of the DPC with the margin and $T_e = 24$ by 4\,\%.
\subsection{Model error}
\label{subsec:model_plant}
\begin{figure}[t]
  \centering
  \IfFileExists{l4dc_model_plant.pdf}{%
    \includegraphics[width=0.7\textwidth]{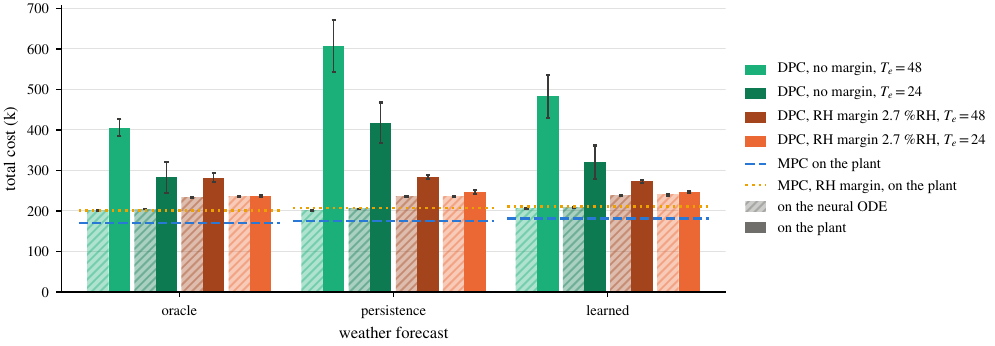}%
  }{%
    \fbox{\parbox[c][4.5cm][c]{1\textwidth}{\centering
      \textbf{Placeholder:} l4dc\_model\_plant.pdf (plot\_paper\_l4dc.py)}}%
  }
  \caption{Total cost of the DPC policies without measurement noise on the neural ODE they
were trained on (hatched) and on the plant (solid), under identical conditions, without
margin and with the 2.7\,\%RH margin, each with $T_e = 48$ and $T_e = 24$, mean over
the four growing periods and five training seeds; error bars: $\pm1$ standard deviation over
the seeds. Dashed: MPC with the exact model on the plant; dotted: the same MPC with the
2.7\,\%RH margin.}

  \label{fig:model_plant}
\end{figure}
Fig.~\ref{fig:model_plant} separates the loss due to model error. On the neural ODE, the DPC
policies without margin reached 200--206$\times10^{3}$, within 13--18\,\% of the exact-model MPC
on the plant, with negligible humidity violations; on the plant, they cost 406--608$\times10^{3}$,
the humidity term rising to 212--413$\times10^{3}$ while the input, crop and temperature terms
changed little. The policies held the humidity on the limit of the model (maximum 75.4\,\%) and
reached 79.5--80.0\,\% on the plant: the model gradient drives the policy onto the constraint of
the model, where model error becomes violation. With $T_e = 48$, the margin raised the cost on
the model (232--237$\times10^{3}$) but left a model--plant gap of 15--21\,\%. Shortening the
episodes to $T_e = 24$ without margin left the model cost unchanged (204--208$\times10^{3}$) but
reduced the gap from 103--202\,\% to 39--104\,\%. With both, the gap fell to 1--5\,\%
(235--240 on the model, 237--246$\times10^{3}$ on the plant) and the maximum humidity from
77.5--77.6\,\% to 76.2--76.7\,\%. The two measures are complementary: the margin covers the
one-step model error, and the shorter episodes limit its accumulation, since over 48 steps the
gradient finds trajectories along which the drifting model underestimates the humidity, in line
with the short model rollouts of model-based RL \citep{janner2019trust}. The remaining
17--19\,\% over the MPC with the same margin is thus already present on the model (14--17\,\%).

An optimal controller on the same model does not do better on the plant. The MPC predicting with
the neural ODE cost 1257--1354$\times10^{3}$ without margin, with the humidity above its limit in
73--79\,\% of the steps, and 316--331$\times10^{3}$ with it, whereas the DPC with $T_e = 24$ cost 22--26\,\% less, again
through humidity (70--82 against 5--12\,\%RH\,h). Along both closed loops, the
one-step humidity error of the neural ODE was similar (RMSE 1.4--1.6\,\%RH), but the MPC planned
the humidity within 0.8\,\%RH of the tightened model limit in 97--98\,\% of the steps, against
8--14\,\% for the DPC. Re-optimising at every step places the state on the constraint whenever
this pays, and so exposes it to the tail of the model error, which a margin sized from the RMSE
does not cover. The advantage of the MPC in Table~\ref{tab:main} thus comes from its exact
model, not from online optimisation.

\subsection{Robustness to measurement noise}
\label{subsec:noise}
\begin{figure*}[t]
  \centering
  \IfFileExists{l4dc_noise.pdf}{%
    \includegraphics[width=\textwidth]{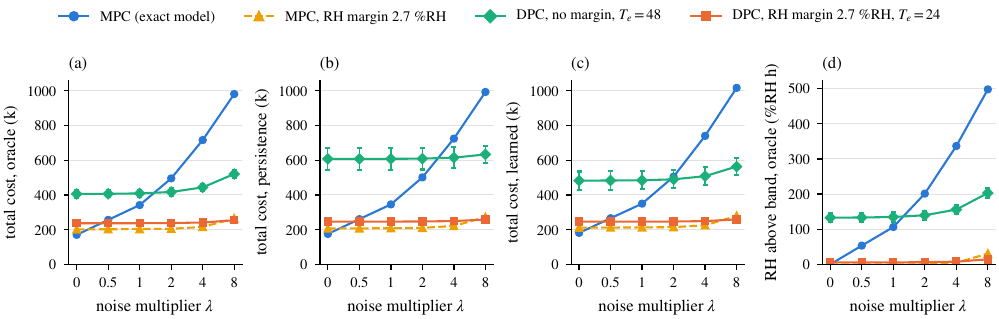}%
  }{%
    \fbox{\parbox[c][4.5cm][c]{0.6\textwidth}{\centering
      \textbf{Placeholder:} l4dc\_noise.pdf (plot\_paper\_l4dc.py)}}%
  }
  \caption{Closed-loop results on the plant against the noise multiplier $\lambda$ ($0$: no
  noise), mean over the four growing periods and five noise seeds: (a)--(c) total cost with the
  oracle, persistence and learned forecast, (d) relative humidity above the band with the oracle
  forecast. DPC: mean over five training seeds; error bars: $\pm1$ standard
  deviation over the training seeds. MPC, RH margin (dashed): the MPC planning against the
  humidity limit lowered by the same 2.7\,\%RH as the DPC; DPC with margin: $T_e = 24$.}
  \label{fig:noise}
\end{figure*}
Without back-off, the MPC was the controller most affected by measurement noise
(Fig.~\ref{fig:noise}a--c): its total cost doubled at $\lambda = 1$ and rose almost sixfold at
$\lambda = 8$ (oracle: $170.0$ to $981.7\times10^{3}$), whereas that of the DPC rose by at most
28\,\% without margin and 7\,\% with it, so that the DPC
with the margin was the cheaper of the two from $\lambda = 0.5$. The MPC holds the relative
humidity on its limit, and its excess follows the sensor error, from 53\,\%RH\,h at
$\lambda = 0.5$ to 498\,\%RH\,h at $\lambda = 8$ (Fig.~\ref{fig:noise}d), against 133 to
203\,\%RH\,h for the DPC without margin and 5 to 14 with it. This advantage, however, stems
mostly from the margin. With the same 2.7\,\%RH margin, the MPC kept the humidity within its
limit up to $\lambda = 2$ (at most 0.1\,\%RH\,h) and was cheaper than the DPC with the margin up
to $\lambda = 4$ with every forecast, by 15--19\,\% up to $\lambda = 2$ and 11--13\,\% at
$\lambda = 4$. Its cost rose by 31--32\,\% from $\lambda = 0$ to $8$ as the noise exceeded the margin (31--35\,\%RH\,h of excess, against 14--17
for the DPC), and at $\lambda = 8$ the DPC was 4--7\,\% cheaper. A constant back-off thus makes
the implicit MPC robust as well; the policy becomes the cheaper controller only when the noise
exceeds the back-off.

\subsection{Generalization to other years}
\label{subsec:years}
\begin{figure*}[t]
  \centering
  \IfFileExists{results_years.pdf}{%
    \includegraphics[width=\textwidth]{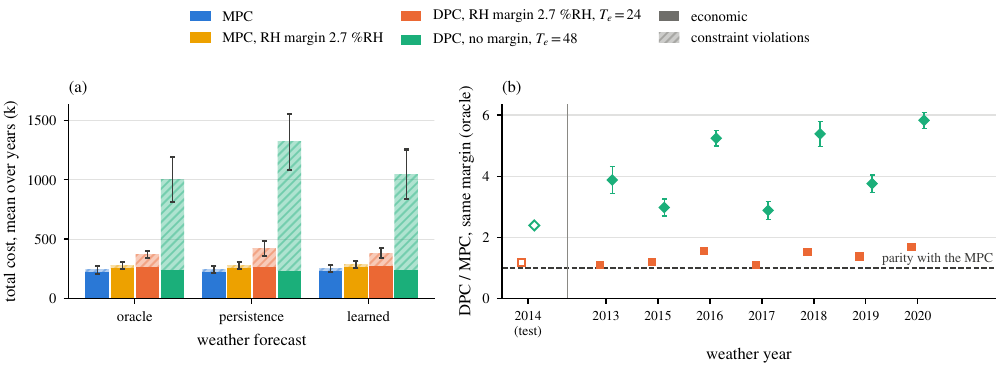}%
  }{%
    \fbox{\parbox[c][4.5cm][c]{0.6\textwidth}{\centering
      \textbf{Placeholder:} results\_years.pdf (generated by plot\_knmi\_years.py)}}%
  }
  \caption{Closed loop on the weather of seven years not used for training (KNMI, Amsterdam Schiphol, 2013 and 2015--2020), one 40-day growing period per year from 12 January, without measurement noise. (a) Total cost, mean over the years, split into the economic part (solid) and the constraint violations (hatched); error bars: $\pm1$ standard deviation over the years. DPC values are the mean over five training seeds; DPC with margin: $T_e = 24$. (b) Total cost of the DPC relative to the MPC with the same margin setting (DPC with margin / MPC with margin, DPC without margin / MPC without margin) in each year, oracle forecast; error bars: $\pm1$ standard deviation over the training seeds; open markers: the four held-out periods of 2014.}
  \label{fig:years}
\end{figure*}
All models and policies were trained on the 2014 record. To test them on unseen weather, the
KNMI records of 2013 and 2015--2020 \citep{knmi_hourly} were converted to the four
disturbances at 15\,min (outdoor CO$_2$, not observed, from the annual Mauna Loa mean with an
offset and diurnal cycle fitted to 2014), and one 40-day growing period was simulated in each
year from 12 January, without noise.
The margin and the shorter episodes lowered the cost of the DPC for every seed, forecast and
year, as on 2014. With the margin, the economic part of the cost
was $263$--$272\times10^{3}$ for the DPC against $253$--$263\times10^{3}$ for the MPC, and the
dry weight was within 1\,\%, but the humidity excess was 44--78\,\%RH\,h against less than 1\,\%RH\,h (Fig.~\ref{fig:years}a). The DPC thus cost 1.33--1.51 times as much as the MPC with the same
margin, against 1.17--1.19 on 2014, and 1.1 to 1.7 times in single years
(Fig.~\ref{fig:years}b); the ratio grew with the mean outdoor temperature of the period
(correlation 0.91), from 1.1 in the cold periods of 2013 and 2017 to 1.5 and 1.7 in the mild
periods of 2016 and 2020.

\subsection{Computational cost and limitations}
Per step, the policy took 0.35\,ms against 0.40--0.45\,s for the NMPC and needs no online
solver, whereas IPOPT failed in 4 of about $1.15\times10^{6}$ steps on 2014. The main limitation of the DPC is
humidity: even with the margin, it exceeded the limit by 5--12\,\%RH\,h on 2014 and
44--78\,\%RH\,h on the unseen years, against at most 3\,\%RH\,h in any year for the exact-model MPC. The margin, set from the one-step model error alone, reduces these violations without removing them, at 7--8\,\% of the economic return. Moreover, all models were trained on one winter, the
exact-model MPC is an idealised benchmark without state estimator, only one margin and two
episode lengths were tested, and the MPC with the learned model was run only without noise.

\section{Conclusion}
\label{sec:conclusion}
For the greenhouse, a DPC policy trained through a learned neural ODE came, on that model,
within 13--18\,\% of the cost of an exact-model NMPC on the plant, but cost two to three times as
much on the plant, almost entirely through humidity violations: the model gradient drives the
policy onto the constraint as the model represents it, where model error becomes violation.
Evaluating each policy on both the model and the plant exposes this loss and should accompany
DPC with learned models. A margin of twice the one-step model error together with training
episodes no longer than the MPC horizon recovered most of it (42--59\,\% lower cost, model--plant
gap 1--5\,\%), whereas either alone left a gap of 15--104\,\%; the episode length is thus a
robustness parameter, not only a performance one. With the same margin, the exact-model MPC
remained cheaper up to four times the nominal noise, so the apparent robustness of the DPC came
mainly from the tightening, although the policy was less sensitive to noise (cost rising by at
most 7\,\% against 31--32\,\%) and cheaper at eight times. The remaining 17--19\,\% over the MPC
with the same margin is the price of the learned model rather than of the explicit policy: the
DPC cost 22--26\,\% less than the same NMPC predicting with the neural ODE, which planned the
humidity on the tightened limit of the model in almost every step. Future work will compare both
controllers along their trade-off between cost and violation over a range of margins, and train
the models and policies over several growing seasons.

\subsection*{Generative AI Use}
The authors used Claude (Anthropic) to assist with drafting and language editing of the manuscript, and with software development, including debugging, refactoring and writing scripts for plotting and for running the experiments on the computing cluster. The authors reviewed, edited, and verified all text produced with this tool, and tested all code produced with it. They take full responsibility for the content of the paper, including its methods, results, and conclusions.

\acks{This research was funded by the Engineering and Physical Sciences Research Council (EPSRC)
and the AgriFoRwArdS Centre for Doctoral Training (CDT) under grant number EP/S023917/1.}

\bibliography{l4dc2027-sample}

@article{mba2025enhancing, 
 title={Enhancing resilience in specialty crop production in a changing climate through smart systems adoption}, 
 author={Mba, Patience Chizoba and Njoku, Judith Nkechinyere and Uyeh, Daniel Dooyum}, 
 journal={Smart Agricultural Technology}, 
 volume={11}, 
 pages={100897}, 
 year={2025}, 
 publisher={Elsevier} 
}

@article{munser2025precise,
  title={Precise and continuous biomass measurement for plant growth using a low-cost sensor setup},
  author={Munser, Lukas and Sathyanarayanan, Kiran Kumar and Raecke, Jonathan and Mansour, Mohamed Mokhtar and Uland, Morgan Emily and Streif, Stefan},
  journal={Sensors},
  volume={25},
  number={15},
  pages={4770},
  year={2025},
  publisher={MDPI}
}

@article{albuja2025microclimate,
  title={Microclimate Characterization of a Low-Tech Greenhouse During a Tomato Crop (Solanum lycopersicum L.) Production Cycle in Chaltura, Imbabura},
  author={Albuja-Illescas, Luis Marcelo and G{\'o}mez-Cabezas, Miguel and J{\'a}come-Aguirre, Gabriel and Arag{\'o}n-Su{\'a}rez, Juan Pablo and Jim{\'e}nez-Lao, Rafael and Pe{\~n}a-Fern{\'a}ndez, Araceli and Lao, Mar{\'\i}a Teresa},
  journal={Plants},
  volume={14},
  number={23},
  pages={3702},
  year={2025},
  publisher={MDPI}
}

@article{rubanova2019latent,
  title={Latent ordinary differential equations for irregularly-sampled time series},
  author={Rubanova, Yulia and Chen, Ricky TQ and Duvenaud, David K},
  journal={Advances in neural information processing systems},
  volume={32},
  year={2019}
}

@article{van2003sensitivity,
  title={Sensitivity analysis of an optimal control problem in greenhouse climate management},
  author={Van Henten, EJ},
  journal={Biosystems Engineering},
  volume={85},
  number={3},
  pages={355--364},
  year={2003},
  publisher={Elsevier}
}

@article{salter2026differential,
  author  = {Salter, Patrick and Wilkerson, Celina and Huang, Qiuhua and Tabares-Velasco, Paulo Cesar and Zhao, Dongbo and Ishchenko, Dmitry},
  title   = {Differential Predictive Control of Residential Building {HVACs} for Enhancing Renewable Local Consumption and Supporting Fast Voltage Control},
  journal = {IEEE Open Access Journal of Power and Energy},
  volume  = {13},
  pages   = {182--195},
  year    = {2026}
}

@book{food2017future,
  title={The future of food and agriculture: Trends and challenges},
  author={FAO},
  year={2017},
  publisher={Fao}
}

@book{van1994greenhouse,
  title={Greenhouse climate management: an optimal control approach},
  author={Van Henten, EJ},
  year={1994},
  publisher={Wageningen University and Research}
}

@article{arnaud2026data,
  title={Data-driven greenhouse climate regulation in lettuce cultivation using BiLSTM and GRU predictive control},
  author={Arnaud, Soumo Emmanuel and Calisti, Marcello and Polydoros, Athanasios},
  journal={Computers and Electronics in Agriculture},
  volume={247},
  pages={111719},
  year={2026},
  publisher={Elsevier}
}

@article{drgovna2022differentiable,
  title={Differentiable predictive control: Deep learning alternative to explicit model predictive control for unknown nonlinear systems},
  author={Drgo{\v{n}}a, J{\'a}n and Ki{\v{s}}, Karol and Tuor, Aaron and Vrabie, Draguna and Klau{\v{c}}o, Martin},
  journal={Journal of Process Control},
  volume={116},
  pages={80--92},
  year={2022},
  publisher={Elsevier}
}

@article{msaad2025rl,
  title={RL-guided MPC for autonomous greenhouse control},
  author={Msaad, Salim and Harraway, Murray and McAllister, Robert D},
  journal={IFAC-PapersOnLine},
  volume={59},
  number={23},
  pages={449--454},
  year={2025},
  publisher={Elsevier}
}

@article{mallick2025reinforcement,
  title={Reinforcement learning-based model predictive control for greenhouse climate control},
  author={Mallick, Samuel and Airaldi, Filippo and Dabiri, Azita and Sun, Congcong and De Schutter, Bart},
  journal={Smart Agricultural Technology},
  volume={10},
  pages={100751},
  year={2025},
  publisher={Elsevier}
}

@inproceedings{boersma2024bayesian,
  title={A bayesian neural ode for a lettuce greenhouse},
  author={Boersma, Sjoerd and Cheng, Xiaodong},
  booktitle={2024 IEEE Conference on Control Technology and Applications (CCTA)},
  pages={782--786},
  year={2024},
  organization={IEEE}
}

@article{bersani2020model,
  title={Model predictive control of smart greenhouses as the path towards near zero energy consumption},
  author={Bersani, Chiara and Ouammi, Ahmed and Sacile, Roberto and Zero, Enrico},
  journal={Energies},
  volume={13},
  number={14},
  pages={3647},
  year={2020},
  publisher={MDPI}
}

@article{morcego2023reinforcement, 
 title={Reinforcement learning versus model predictive control on greenhouse climate control}, 
 author={Morcego, Bernardo and Yin, Wenjie and Boersma, Sjoerd and Van Henten, Eldert and Puig, Vicen{\c{c}} and Sun, Congcong}, 
 journal={Computers and Electronics in Agriculture}, 
 volume={215}, 
 pages={108372}, 
 year={2023}, 
 publisher={Elsevier} 
}

@article{jung2020model, 
 title={Model predictive control via output feedback neural network for improved multi-window greenhouse ventilation control}, 
 author={Jung, Dae-Hyun and Kim, Hak-Jin and Kim, Joon Yong and Lee, Taek Sung and Park, Soo Hyun}, 
 journal={Sensors}, 
 volume={20}, 
 number={6}, 
 pages={1756}, 
 year={2020}, 
 publisher={MDPI} 
}

@article{xu2020performance, 
 title={Performance of a water-circulating solar heat collection and release system for greenhouse heating using an indoor collector constructed of hollow polycarbonate sheets}, 
 author={Xu, Weiwei and Song, Weitang and Ma, Chengwei}, 
 journal={Journal of Cleaner Production}, 
 volume={253}, 
 pages={119918}, 
 year={2020}, 
 publisher={Elsevier} 
}

@article{yu2025prediction,
  title={Prediction and control of greenhouse temperature: Methods, applications, and future directions},
  author={Yu, Jingxin and Sun, Congcong and Zhao, Jinpeng and Ma, Lushun and Zheng, Wengang and Xie, Qiuju and Wei, Xiaoming},
  journal={Computers and Electronics in Agriculture},
  volume={237},
  pages={110603},
  year={2025},
  publisher={Elsevier}
}

@article{panagopoulos2025cascaded, 
 title={A Cascaded Economic Model Predictive Control Approach to Greenhouse Climate Control}, 
 author={Panagopoulos, Ioannis and Mcallister, Robert D and Van Mourik, Simon and Keviczky, Tam{\'a}s}, 
 journal={IFAC-PapersOnLine}, 
 volume={59}, 
 number={23}, 
 pages={443--448}, 
 year={2025}, 
 publisher={Elsevier} 
}

@article{svensen2024chance, 
 title={Chance-constrained stochastic MPC of greenhouse production systems with parametric uncertainty}, 
 author={Svensen, Jan Lorenz and Cheng, Xiaodong and Boersma, Sjoerd and Sun, Congcong}, 
 journal={Computers and Electronics in Agriculture}, 
 volume={217}, 
 pages={108578}, 
 year={2024}, 
 publisher={Elsevier} 
}

@book{van2010optimal, 
 title={Optimal control of greenhouse cultivation}, 
 author={Van Straten, Gerrit and van Willigenburg, Gerard and van Henten, Eldert and van Ooteghem, Rachel}, 
 year={2010}, 
 publisher={CRC press} 
}

@article{blasco2007model, 
 title={Model-based predictive control of greenhouse climate for reducing energy and water consumption}, 
 author={Blasco, Xavier and Mart{\'\i}nez, Miguel and Herrero, Juan M and Ramos, Cesar and Sanchis, Javier}, 
 journal={Computers and electronics in agriculture}, 
 volume={55}, 
 number={1}, 
 pages={49--70}, 
 year={2007}, 
 publisher={Elsevier} 
}

@online{knmi_hourly,
  author = {{Royal Netherlands Meteorological Institute (KNMI)}},
  title  = {Uurgegevens van het weer in Nederland},
  year   = {2021},
  url    = {https://www.knmi.nl/nederland-nu/klimatologie/uurgegevens},
  urldate = {2026-11-19},
  note   = {Hourly weather observations, station 240, Amsterdam Schiphol}
}

@article{bemporad2002explicit,
  title={The explicit linear quadratic regulator for constrained systems},
  author={Bemporad, Alberto and Morari, Manfred and Dua, Vivek and Pistikopoulos, Efstratios N.},
  journal={Automatica},
  volume={38},
  number={1},
  pages={3--20},
  year={2002},
  doi={10.1016/S0005-1098(01)00174-1}
}

@article{hertneck2018learning,
  title={Learning an approximate model predictive controller with guarantees},
  author={Hertneck, Michael and K{\"o}hler, Johannes and Trimpe, Sebastian and Allg{\"o}wer, Frank},
  journal={IEEE Control Systems Letters},
  volume={2},
  number={3},
  pages={543--548},
  year={2018},
  doi={10.1109/LCSYS.2018.2843682}
}

@inproceedings{chen2018neural,
  title={Neural ordinary differential equations},
  author={Chen, Ricky T. Q. and Rubanova, Yulia and Bettencourt, Jesse and Duvenaud, David K.},
  booktitle={Advances in Neural Information Processing Systems},
  volume={31},
  pages={6571--6583},
  year={2018},
  note={arXiv:1806.07366}
}

@article{hewing2020learning,
  title={Learning-based model predictive control: Toward safe learning in control},
  author={Hewing, Lukas and Wabersich, Kim P. and Menner, Marcel and Zeilinger, Melanie N.},
  journal={Annual Review of Control, Robotics, and Autonomous Systems},
  volume={3},
  pages={269--296},
  year={2020}
}

@article{mayne2005robust,
  title={Robust model predictive control of constrained linear systems with bounded disturbances},
  author={Mayne, David Q. and Seron, Mar{\'\i}a M. and Rakovi{\'c}, Sa{\v{s}}a V.},
  journal={Automatica},
  volume={41},
  number={2},
  pages={219--224},
  year={2005},
  doi={10.1016/j.automatica.2004.08.019}
}

@inproceedings{janner2019trust,
  title={When to trust your model: Model-based policy optimization},
  author={Janner, Michael and Fu, Justin and Zhang, Marvin and Levine, Sergey},
  booktitle={Advances in Neural Information Processing Systems},
  volume={32},
  pages={12519--12530},
  year={2019},
  note={arXiv:1906.08253}
}

\appendix

\section{Greenhouse model}
\label{app:model}
The lettuce greenhouse model of \citet{van1994greenhouse} accounts for photosynthesis,
respiration and transpiration of the crop and for the exchange of heat, CO$_2$ and water vapour
with the outside air through ventilation. It has the nonlinear state-space form
\begin{equation}
  \dot{x}(t) = f\bigl(x(t), u(t), d(t), p\bigr), \qquad
  y(t) = h\bigl(x(t), p\bigr),
  \label{eq:plant}
\end{equation}
with state $x = [x_1, \dots, x_4]^\top$, control input $u = [u_1, u_2, u_3]^\top$, weather
disturbance $d = [d_1, d_2, d_3, d_4]^\top$ and parameter vector $p \in \mathbb{R}^{28}$. The
states are the crop dry weight $x_1$ (kg\,m$^{-2}$), the indoor CO$_2$ concentration $x_2$
(kg\,m$^{-3}$), air temperature $x_3$ ($^\circ$C) and humidity $x_4$ (kg\,m$^{-3}$); the inputs
are the CO$_2$ supply rate $u_1$ (mg\,m$^{-2}$\,s$^{-1}$), the ventilation rate $u_2$
(mm\,s$^{-1}$) and the heating power $u_3$ (W\,m$^{-2}$); the disturbances are the solar
radiation $d_1$ (W\,m$^{-2}$) and the outdoor CO$_2$ concentration $d_2$ (kg\,m$^{-3}$),
temperature $d_3$ ($^\circ$C) and humidity $d_4$ (kg\,m$^{-3}$). The functions $f$ and $h$ and
the parameter values are given in \citet{van1994greenhouse}. The output
$y = [y_1, y_2, y_3, y_4]^\top$ expresses the state in the quantities in which the climate
requirements are specified: crop dry weight in g\,m$^{-2}$, CO$_2$ concentration in ppm, air
temperature in $^\circ$C and relative humidity in \%. The mapping $h$ is nonlinear, because the
conversion of CO$_2$ concentration and humidity depends on the air temperature.

The control inputs are bounded by the capacity of the actuators and by the rate at which they
can be changed,
\begin{equation}
  0 \le u_k \le u_{\max}, \qquad
  |u_k - u_{k-1}| \le 0.1\,u_{\max},
  \label{eq:input_limits}
\end{equation}
with $u_{\max} = [1.2,\ 7.5,\ 150]^\top$ in the units above. The discrete-time plant
\eqref{eq:plant_discrete} integrates \eqref{eq:plant} over one sampling period with a
fourth-order Runge--Kutta step, with inputs and disturbances held constant. Each growing period
starts from the state of a young crop, $x_0 = [0.0035,\ 0.001,\ 15,\ 0.008]^\top$. The weather is
a 324-day record that starts on 9 January 2014 and matches the KNMI hourly observations at
Amsterdam Schiphol \citep{knmi_hourly}, with a correlation of 0.98 in outdoor temperature. Of its
324 days, days 3 to 55 are held out: no model or policy is trained on them. The four growing
periods evaluated start on days 3, 5, 13, and 14, chosen at random among the first 20 days.

\section{Implementation details}
\label{app:impl}
\emph{Climate limits.} Table~\ref{tab:limits} lists the limits of Section~\ref{sec:ocp}.
\begin{table}[h]
  \centering
  \caption{Climate limits on the outputs.}
  \label{tab:limits}
  \begin{tabular}{lcc}
    \hline
    Output & Day & Night \\
    \hline
    CO$_2$ concentration $y_2$ [ppm] & $[800,\ 1600]$ & $[0,\ 1600]$ \\
    Air temperature $y_3$ [$^\circ$C] & $[15,\ 20]$ & $[10,\ 15]$ \\
    Relative humidity $y_4$ [\%] & $[50,\ 75]$ & $[50,\ 75]$ \\
    \hline
  \end{tabular}
\end{table}

\emph{NMPC.} The NMPC solves \eqref{eq:ocp} with the plant model by multiple shooting, using
CasADi and IPOPT with exact Hessians, at most 300 iterations, and a warm start from the shifted
previous solution. The non-smooth penalty terms of \eqref{eq:stage_cost} are reformulated with
slack variables, which gives an equivalent smooth problem, and the 1600\,ppm CO$_2$ limit is
additionally imposed as a hard constraint from the second predicted state on.

\emph{Neural ODE.} The network $f_\theta$ in \eqref{eq:node} has $11$ inputs, one hidden layer of
$32$ units with hyperbolic tangent activation, and $4$ linear outputs; the derivative has its own
normalization constants $\mu_{\dot{x}}$ and $\sigma_{\dot{x}}$, computed from the finite
differences $(x_{k+1} - x_k)/T_s$. The training data consist of $M = 2000$ one-day trajectories
of the plant, each of $96$ periods, generated with randomly varying inputs within the actuator
limits and with weather from the training part of the record, which gives $192\,000$ transitions
$(x_k, u_k, d_k, x_{k+1})$. The parameters $\theta$ minimise the error between the state
predicted by one fourth-order Runge--Kutta step of \eqref{eq:node} and $x_{k+1}$, scaled by
$T_s\,\sigma_{\dot{x}}$, with AdamW for $500$ epochs, batch size $256$, an initial learning rate
of $3\times10^{-4}$ with cosine decay, weight decay $10^{-5}$ and gradient-norm clipping. One step
ahead on held-out weather, its RMSE was 0.02\,g\,m$^{-2}$ in dry weight, 12.5\,ppm in CO$_2$,
0.03\,$^\circ$C in temperature and 1.24\,\% in relative humidity; six hours ahead in open loop,
0.40\,g\,m$^{-2}$, 60\,ppm, 0.11\,$^\circ$C and 2.76\,\%.

\emph{Weather forecast.} A gated recurrent unit with $64$ hidden units reads the last $24$
periods of normalized weather, together with the time of day encoded as $(\sin, \cos)$, and maps
them to a $32$-dimensional latent state, which evolves according to $\dot{z} = g_\psi(z, t)$,
with $g_\psi$ a network of two hidden layers of $64$ units and hyperbolic tangent activation,
integrated with one fourth-order Runge--Kutta step per period. A linear decoder maps each latent
state to a correction of the last measured weather, and negative radiation is clipped to zero.
The model is trained on windows of the training part of the record to minimise the mean squared
error over the $24$-step horizon, with the last $15\,\%$ of the training period kept for
validation (AdamW, learning rate $10^{-3}$, batch size $256$, $120$ epochs). Six hours ahead, it
reduced the RMSE of persistence from 142 to 101\,W\,m$^{-2}$ for radiation, from 2.02 to
1.56\,$^\circ$C for outdoor temperature and from 49.8 to 38.2\,mg\,m$^{-3}$ for outdoor CO$_2$,
but not for outdoor humidity (0.61\,g\,m$^{-3}$ in both cases); one step ahead, persistence is
slightly more accurate.

\emph{DPC training.} The policy network uses exponential linear unit activations. Initial
conditions are drawn from the states and inputs of the training trajectories that lie within a
realistic operating range. In the colder episodes, the outdoor temperature is lowered by a random
shift between $3$ and $10\,^\circ$C, the solar radiation is scaled by a random factor between
$0.25$ and $0.7$, and the outdoor absolute humidity is scaled so that the outdoor relative
humidity is unchanged; for the learned forecast, the weather model is run on the colder weather
as well. In each epoch, $64$ episodes are simulated and one step of the Adam optimiser is taken,
with an initial learning rate of $10^{-3}$, cosine decay and gradient-norm clipping. A small
penalty on network outputs of large magnitude keeps the sigmoid in \eqref{eq:policy_out} away
from saturation. Every ten epochs, the cost is evaluated on a fixed validation set of $128$
episodes. Training runs for $6000$ epochs.

\emph{Measurement noise.} The controllers receive
$\tilde{x}_k = \operatorname{clip}(x_k + \lambda\, \sigma \odot \varepsilon_k,\, x_{\min},\, x_{\max})$,
with $\varepsilon_k$ standard normal and
$\sigma = [5\times10^{-4},\ 10^{-5},\ 0.1,\ 5\times10^{-5}]^\top$ in the units of the states,
which at $\lambda = 1$ corresponds to a standard deviation of about $0.5$\,g\,m$^{-2}$ in dry
weight, $5$\,ppm in CO$_2$, $0.1\,^\circ$C in temperature and 0.3--0.4\,\% in relative humidity.
The controllers use $\tilde{x}_k$ in place of $x_k$, including in the CO$_2$ rules, whereas the
plant and the cost use the true state.

\emph{Economic performance indicator.} Following \citet{morcego2023reinforcement},
\begin{equation}
\mathrm{EPI} = c_{\mathrm{pri},1} + c_{\mathrm{pri},2}\, x_1(t_f)
 - T_s \sum_{k=0}^{K-1} \bigl( c_{q}\, u_{3,k} + c_{\mathrm{CO_2}}\, 10^{-6} u_{1,k} \bigr),
\label{eq:epi}
\end{equation}
with the final dry weight $x_1(t_f)$ in kg\,m$^{-2}$, $K = 3840$ the number of steps,
$c_{\mathrm{pri},1} = 1.8$\,Hfl\,m$^{-2}$, $c_{\mathrm{pri},2} = 16$\,Hfl\,kg$^{-1}$,
$c_q = 6.35\times10^{-9}$\,Hfl\,J$^{-1}$ and $c_{\mathrm{CO_2}} = 0.42$\,Hfl\,kg$^{-1}$.

\emph{Timing.} The reported times are wall-clock times per control step, measured with a
high-resolution timer inside the closed-loop runs. For the DPC they cover the conversion of
state, previous input and forecast to tensors, the forward pass and the output map
\eqref{eq:policy_out}; for the NMPC, the update of the CasADi parameters and the IPOPT solve.
Forecast generation and the CO$_2$ rules are excluded from both. On the cluster (CPU nodes, 2--8
cores), the policy took 0.35\,ms on average against 0.40--0.45\,s for the NMPC, 0.84--0.89\,s
for the NMPC with the margin and 1.1--1.2\,s for the NMPC predicting with the neural ODE.
Re-timed on a single machine with one thread (Intel Core i5-13500H, 187 steps after five warm-up
steps), the policy took 0.32\,ms (median; 0.41\,ms mean) and the NMPC 343\,ms (median; 346\,ms
mean, 427\,ms maximum). Including the CO$_2$ rules, a full DPC step took 0.35\,ms (median) with
the oracle forecast; with the learned forecast, generating the forecast added 9.2\,ms, which the
MPC with that forecast needs as well.

\section{Control behaviour of one DPC policy}
\label{app:seed1}
\begin{figure}[h]
  \centering
  \includegraphics[width=\textwidth]{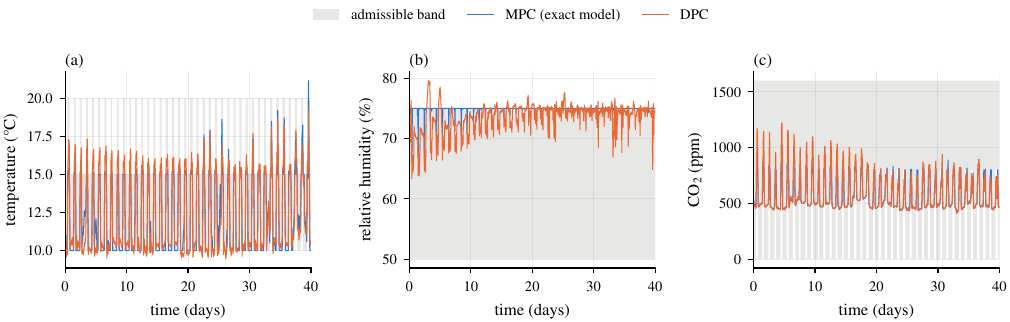}
  \caption{Climate over the 40-day growing period starting on day 3, without measurement noise
  and with the oracle forecast, under MPC (exact model) and the DPC policy of seed~1 without
  margin: (a) air temperature, (b) relative humidity, (c) CO$_2$ concentration. Shaded:
  admissible band.}
  \label{fig:climate}
\end{figure}
\begin{figure}[h]
  \centering
  \includegraphics[width=\textwidth]{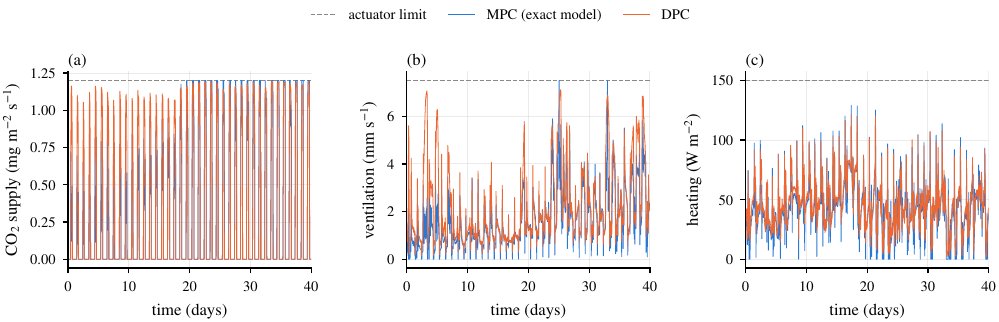}
  \caption{Control inputs over the same period and runs as Fig.~\ref{fig:climate}: (a) CO$_2$
  supply, (b) ventilation, (c) heating. Dashed: actuator limit.}
  \label{fig:inputs}
\end{figure}
\begin{figure}[h]
  \centering
  \includegraphics[width=0.55\textwidth]{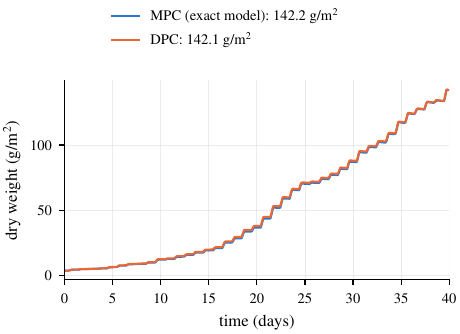}
  \caption{Crop dry weight over the same period and runs as Fig.~\ref{fig:climate}; the final
  values are given in the legend.}
  \label{fig:drymatter}
\end{figure}
Figs.~\ref{fig:climate}--\ref{fig:drymatter} and Table~\ref{tab:results} show how the MPC and
the DPC policy of seed~1 without margin reached the results of Section~\ref{subsec:noisefree}.
Their crops grew almost identically, to 142.2 and 142.1\,g\,m$^{-2}$ of dry weight at the end of
this period (Fig.~\ref{fig:drymatter}), so the two controllers differ in the climate they produce
rather than in growth. The MPC exploits its exact model. It holds the relative humidity on the
75\,\% limit, within 0.5\,\% of it in 98\,\% of the steps over the four periods, and lets the air
cool to the 10\,$^\circ$C lower bound at night; this is the cheapest admissible climate. The DPC
has the same nights on average (10.6 against 10.5\,$^\circ$C), slightly warmer days, and
ventilates and heats more (Fig.~\ref{fig:inputs}b,c); both supply CO$_2$ at or near its maximum
for much of the day (Fig.~\ref{fig:inputs}a). Its humidity is lower on average (73.4\,\%) but
less regular: it overshoots to about 79\,\% early in the season (Fig.~\ref{fig:climate}b) and
later fluctuates around the limit, and its humidity term accounts for $195\times10^{3}$ of the
$201\times10^{3}$ difference in violation cost. Its temperature falls below the band in 17\,\% of
the steps, mostly at night. The CO$_2$ violation cost, similar for both ($12$--$15\times10^{3}$),
reflects the plant: the greenhouse must be ventilated to remove moisture, so that even at the
maximum CO$_2$ supply the concentration often stays below the 800\,ppm daytime limit
(Fig.~\ref{fig:climate}c). With the persistence and learned forecasts, this oracle-trained policy
reached $385.4$ and $412.3\times10^{3}$, below the policies trained with those forecasts. That
persistence is slightly cheaper than the oracle forecast ($385.4$ against $388.5\times10^{3}$)
reflects the violation cost alone ($211.7$ against $214.8\times10^{3}$): without margin, the cost
of this policy on the plant is dominated by humidity violations caused by model error rather
than forecast error, and the difference, 0.8\,\%, is well within the spread over training seeds
in Table~\ref{tab:main} ($\pm21\times10^{3}$).

\begin{table}[t]
\caption{Single-policy breakdown, \textbf{training seed~1 only, without humidity margin} (not
the five-seed means of Table~\ref{tab:main}): closed-loop results without measurement noise,
mean over the four 40-day growing periods, for the oracle (O), persistence (P) and learned (L)
forecasts. Each DPC policy was trained with the forecast it is evaluated with. Costs in
$10^{3}$ units of the stage cost \eqref{eq:stage_cost}.}
\label{tab:results}
\centering
\setlength{\tabcolsep}{6pt}
\begin{tabular}{lrrrrrr}
\hline
 & \multicolumn{3}{c}{MPC (exact model)} & \multicolumn{3}{c}{DPC (seed 1, no margin)} \\
 & O & P & L & O & P & L \\
\hline
\multicolumn{7}{l}{\textit{Objective}} \\
Total cost                        &  170.0 &  175.2 &  181.2 &  388.5 &  625.9 &  511.8 \\
Violation cost                    &   13.9 &   20.2 &   13.5 &  214.8 &  456.2 &  334.5 \\
\quad of which CO$_2$             &   12.4 &   12.2 &   12.5 &   15.2 &   13.4 &   14.2 \\
\quad of which temperature        &    1.5 &    8.0 &    0.6 &    4.4 &   11.4 &    4.7 \\
\quad of which humidity           &    0.0 &    0.0 &    0.5 &  195.2 &  431.4 &  315.5 \\
\hline
\multicolumn{7}{l}{\textit{Climate}} \\
RH above 75\,\% (\% steps)        &    0.0 &    0.0 &    0.1 &   20.3 &   37.1 &   31.9 \\
RH excess (\%RH\,h)               &    0.0 &    0.0 &    0.3 &    122 &    270 &    197 \\
Temp.\ below (\% steps)           &    4.9 &    6.5 &    5.1 &   17.3 &   23.6 &   16.7 \\
Temp.\ excess ($^\circ$C\,h)      &   19.1 &   99.6 &    7.1 &   55.5 &    142 &   59.1 \\
Max.\ temp.\ exc.\ ($^\circ$C)    &   1.48 &   4.57 &   2.29 &   2.93 &   4.94 &   2.17 \\
\hline
\multicolumn{7}{l}{\textit{Economics}} \\
Dry weight (g\,m$^{-2}$)          &  171.5 &  171.6 &  170.7 &  170.3 &  171.9 &  170.6 \\
Heating cost (Hfl\,m$^{-2}$)      &   0.89 &   0.88 &   0.96 &   0.97 &   0.95 &   0.99 \\
CO$_2$ cost (Hfl\,m$^{-2}$)       &   0.42 &   0.41 &   0.41 &   0.48 &   0.49 &   0.48 \\
EPI (Hfl\,m$^{-2}$)               &   3.24 &   3.25 &   3.16 &   3.08 &   3.12 &   3.05 \\
\hline
\end{tabular}
\end{table}

\end{document}